\documentclass[aip,reprint]{revtex4-2}
\usepackage{amsfonts,amsmath,bm,amssymb,color}
\usepackage{graphicx}
\usepackage[makeroom]{cancel}
\usepackage[normalem]{ulem}

\definecolor{burgundy}{rgb}{0.5, 0.0, 0.13}
\definecolor{bostonuniversityred}{rgb}{0.8, 0.0, 0.0}
\definecolor{dukeblue}{rgb}{0.0, 0.0, 0.61}
\definecolor{ao(english)}{rgb}{0.0, 0.5, 0.0}
\definecolor{darkmagenta}{rgb}{0.55, 0.0, 0.55}
\definecolor{armygreen}{rgb}{0.29, 0.33, 0.13}
\definecolor{coquelicot}{rgb}{1.0, 0.22, 0.0}
\definecolor{fucsiak}{rgb}{0.4, 0.08, 0.4}
\definecolor{airforceblue}{rgb}{0.36, 0.54, 0.66}
\definecolor{brown(traditional)}{rgb}{0.59, 0.29, 0.0}
\definecolor{electricultramarine}{rgb}{0.25, 0.0, 1.0}
\definecolor{champagne}{rgb}{0.97, 0.91, 0.81}
\definecolor{chromeyellow}{rgb}{1.0, 0.65, 0.0}
\definecolor{cornellred}{rgb}{0.7, 0.11, 0.11}
\definecolor{cobalt}{rgb}{0.0, 0.28, 0.67}

\usepackage[unicode=true,bookmarksnumbered,colorlinks=true, citecolor=burgundy, linkcolor=blue, urlcolor=cobalt]{hyperref}

\begin{document}
\title{Formation of regular structures from deposited particles on the bottom in a periodic flow}
\author{Leon L. Ogorodnikov}
\email{logorodnikov@hse.ru}
\author{Sergey S. Vergeles}
\email{ssver@itp.ac.ru}

\affiliation{Landau Institute for Theoretical Physics, Russian Academy of Sciences,\\1-A Akademika Semenova av., 142432 Chernogolovka, Russia}
\affiliation{National Research University Higher School of Economics, Faculty of Physics,\\Myasnitskaya 20, 101000 Moscow, Russia}

\begin{abstract}
    We consider the linear stage of ripple formation on a sediment surface, with an oscillatory viscous fluid flow imposed above it. The dependence of the ripple wavelength is determined analytically as a function of the problem parameters. The regime of small amplitude of the fluid motion over the bottom is considered. We calculate analytically the mean shear stress at the bottom and find its dependence on the ripple wavenumber. Within general model of particles flux in the bedload regime we developed linear instability approach that allows to obtain marginal stability curve, the critical values for parameters of flow and particles and the most unstable mode. We also discuss the applicability of developed theory and suggest parameters of flow, characteristics of fluid and particles for conducting an experiment which would correspond to the considered regime.
\end{abstract}


\maketitle




\section{Introduction}

Structures formed by sediment on a bottom surface in a periodic in time flow of a viscous fluid arise in a wide class of natural phenomena and engineering applications \cite{charru2013sand}. In particular, such structures appear both in rivers and water channels \cite{best2005fluid}, in coastal areas \cite{de2021impact,marin2024cross}, as well as in hydraulic structures and industrial pipelines \cite{schaflinger1995experimental,stevenson2001transport}. The first experiments in which the formation of periodic sand structures from deposited sand in an oscillating water flow was observed were conducted as early as the first half of the 20th century \cite{bagnold1946motion}. An extended substrate with sand was immersed in a vessel of water, which was oscillated harmonically with frequency $\omega$ along the direction of the long side of the substrate. The formation of sand strips located periodically at a distance $\Lambda$ between adjacent strips (corresponding wavenumber $K=2\pi/\Lambda$) was observed. Two types of ripples were identified. The first type was called rolling-grain ripple. These ripples arise at the initial stage of the structure formation on an almost flat surface, with the height $h$ of the emerging crests being small compared to the ripple period, $Kh\lesssim0.5$, see Refs.~\onlinecite{sleath1976rolling,manohar1955mechanics}. The second type was called vortex ripple, which crests' height becomes significant, $Kh \sim 1$, and where vortices between each neighbour crests were observed.

Analytical consideration of the fluid motion above the ripples was carried out in Ref.~\onlinecite{lyne1971unsteady} in various limits assuming that the ripples can be considered as a rigid bottom of a wave harmonic form. The key result is the bottom induces a secondary mean flow periodic in the horizontal direction. Near the bottom, the horizontal projection of the flow is divergent above the troughs and convergent above the crests of the bottom. This provides a qualitative explanation of the formation mechanism for the ripples. The height $h$ of the bottom undulations was assumed to be small, $h/\delta\ll1$, where $\delta=\sqrt{2\nu/\omega}$ and $\nu$ is the kinematic viscosity coefficient. In fact, the work uses the small bottom steepness parameter $Kh\ll1$, which corresponds to weak bottom curvature. For small amplitudes $A$ of the fluid above boundary layer, $KA\ll1$, the cases $K\delta\ll1$ and $K\delta\gg1$ were investigated in details including the velocity field. The results for large and small $K\delta$ coincide with those obtained in Ref.~\onlinecite{schlichting1932berechnung}, where a mean flow in the boundary layer of a fluid oscillating around a cylinder was observed \cite{schlichting1932berechnung, schlichting1961boundary}. In a similar formulation, the mean velocity field for the case $K\delta\gg1$ was obtained even earlier in Ref.~\onlinecite{rayleigh1884circulation}.
In Ref.~\onlinecite{uda1975solution}, an explicit expression for the stream function for the mean flow is provided at arbitrary $K\delta$. Furthermore, the analytical expression for the mean velocity of the oscillating flow above rigid wavy bottom was obtained independently \cite{sleath1974mass} with more general boundary conditions. The behavior of the flow of oscillating fluid over rigid wavy bottom was studied within analytical approximation and numerically in Refs.~\onlinecite{hara1990oscillating,hara1990centrifugal} for the parameter ranges, $KA\ll1,Kh\sim1,K\delta\ll1$ and $KA\sim1,Kh\ll1,K\delta\ll1$, that were not considered at the previous articles. In Ref.~\onlinecite{hara1990centrifugal} the formation of centrifugal instability was observed. Such instability is characterised by the emerging of flow modulation in the spanwise direction and develops at large or moderate values of Taylor number $T_L\sim Kh\cdot(KA)^2/(K\delta)\gtrsim1$. Large amplitudes $KA\gg1$ are more complicated for mathematical treatment, although the case is more common in nature and experiment. In the limit, based on the theory developed in Ref.~\onlinecite{benjamin1959shearing}, an expression in integral form for the mean velocity field at small $K\delta\ll1$ was obtained in Ref.~\onlinecite{lyne1971unsteady}. The parameter range $K\delta(KA)^{1/3}\ll1$ was investigated separately, where the velocity field was explicitly calculated. In Ref.~\onlinecite{sleath1976rolling} the expression for the mean velocity field at $KA\gg1$ was given based on Ref.\onlinecite{lyne1971unsteady} with some corrections.

A flow of liquid sweeps the sediment leading to its movement. We consider complete coverage of the bottom by the sand, which requires that the sand depth is everywhere much larger than the single particle size. If the particles are heavy enough \cite{bagnold1956flow} and the particle diameter $d$ is small compared both to the thickness of the viscous layer $\delta$ and to the ripple wavelength $\Lambda$, the aggregate of the particles can be considered as a quasi-continuous medium. The flow affects only a surface layer of sand of thickness $\gtrsim d$ \cite{charru2013sand}, so that the bottom shape change is determined by a particle surface flux whereas the inner sand remains at rest. Starting from Ref.~\onlinecite{shields1936application} it is believed that for particles to start moving, a resulting shear stress (per unit fluid density) $\tau$ greater than some threshold value $\tau_{th}=\theta_{th} (s-1)gd$ needs to be applied, where $s$ is the density of the particles normalized to the fluid density, $g$ is the gravitational acceleration, $\theta_{th}$ is some threshold value of dimensionless shear stress. For an inclined bottom, the value of the threshold stress depends on the angle and turns to zero at the angle of repose $\chi\sim1\,\text{rad}$ \cite{bagnold1973nature}. In our paper we will assume that the typical values of the shear stress $\tau\gg\tau_{th}$. In the limit and for laminar flows considered here, empirical models reviewed in Ref.~\onlinecite{ouriemi2009sediment} give mainly power-like dependence of the surface flux on the resulting shear stress. The latter is the sum of the shear stress arising in the fluid at the boundary with the sand and the term responsible for particles' rolling down along the inclined surface due to the gravity \cite{bagnold1956flow}. A detailed review of various models of particle surface flux in a fluid was presented in Refs.~\onlinecite{amoudry2008review,engelund1970instability}.

Using these models, a number of numerical studies were carried out considering the formation of periodic structures on a sandy bottom. In Ref.~\onlinecite{blondeaux1990sand}, the dependence of the particle surface flux on the resulting shear stress was assumed to be a power law, the coefficients used and the exponent were in agreement with experiments \cite{grass1982bed,sleath1978measurements}. The combined equations for fluid and sand motion were solved numerically for arbitrary  $KA\gtrsim 1$ and $K\delta$ with time-dependent boundary conditions and the most unstable modes were found. In Ref.~\onlinecite{vittori1990sand}, the nonlinear processes of one-dimensional structure formation were investigated, allowing the determination of the final crest height due to saturation. Subsequently, in Refs.~\onlinecite{vittori1992sand,roos2001sand}, the emergence of one-dimensional and two-dimensional periodic structures were studied (mostly numerically), and the mechanisms of their formation were described. Despite the large number of works based on numerical models, there is currently no consistent analytical theory describing not just the periodic flow over a weakly curved surface, but also the sand flux induced by the flow, including the initial stage of the ripple formation process on a surface formed by deposited particles.

In this work, we consider laminar oscillating flow with zero mean component far above the ripples. We consider the formation of the ripples analytically in the limit $KA\ll1$ for arbitrary $K\delta$  at small $Kh\ll1$. In this parameters range Taylor number $T_L\sim Kh(KA)^2/(K\delta)\ll1$ thus centrifugal instability\cite{hara1990centrifugal} do not develop in our case so bottom instability develops only along wave propagation direction. Assuming the mean movement of the bottom surface is much slower than the oscillating velocity flow above the boundary layer, first we find the tangential shear stress $\tau$ created by the liquid above the bed surface using the result obtained in Refs.~\onlinecite{lyne1971unsteady,uda1975solution}. The stress has a single positive maximum at moderate $K\delta\sim1$. Second, we use sand flux model described in Ref.~\onlinecite{blondeaux1990sand} to implement analytically linear stability approach to find a dependence of the growth increment of the bottom crest amplitude on the parameter $\epsilon=K\delta$.

The positive maximum of this function determines the most unstable mode of the bottom surface. The process of bottom periodic structure formation is a threshold one \cite{blondeaux1990sand}. In our work we found that the most unstable mode has moderate $\epsilon^*=K^*\delta\sim1$ if the threshold is slightly exceeded, and the mode has large wave number $\epsilon^\ast\gg1$ when the threshold is much exceeded. Both cases are not typical from the point of view of experimental realizations presented in literature.  Seemingly for this
reason, we did not find any numerical results in the literature for the limit we are examining. We provide examples of characteristic system parameters (liquid and sediment densities, liquid viscosity, particle size, frequency and amplitude of liquid oscillations, ripples wavelength and dimensions of experimental setup) where the limit considered in our work can be achieved.

\section{Bottom shear stress}
\label{sec:flow}

Consider a fluid layer of depth $D$ above a rigid, wavy bottom of the form $z=h\cos (Kx)$, where $x$ is the coordinate along the surface and $z$ is the vertical coordinate. The wave period $\Lambda=2\pi/K$ lies between the two other scales, $h\ll \Lambda \ll D$. Far above the ripples, at $z\gg \Lambda$, the fluid experiences horizontal harmonic oscillations in $x$-direction with frequency $\omega$ and amplitude $A$. The amplitude is small compared to the ripple wavelength,
\begin{equation}\label{small-KA-inequality}
    KA \ll 1.
\end{equation}
The problem is uniform along the $y$-direction so the velocity component $u_y=0$. Using the framework developed in \cite{lyne1971unsteady,uda1975solution}, we have calculated the mean in time value of the tangent stress at the surface, see Appendix \ref{sec:app:00}. The main results are as follows.

The shear stress (per mass density of liquid) near the wavy bottom is $\tau = \left.\nu \partial_\eta u_\xi\right\vert_{\eta=0}$, where $\eta$, $\xi$ are the normal and tangent coordinates correspondingly. Considering the linear stability problem, is it sufficient to keep in the the shear stress only the first order in small $Kh$:
\begin{eqnarray}
    \tau = \tau^{\scriptscriptstyle (0)} + Kh\tau^{\scriptscriptstyle (1)}.
\end{eqnarray}
The shear stress $\tau^{\scriptscriptstyle (0)}$ corresponds to the flow over an undisturbed flat bottom:
\begin{eqnarray}\label{tau-0}
    \tau^{\scriptscriptstyle (0)} = \left.\nu\partial^2_\eta  {\psi^{\scriptscriptstyle (0)}}\right\vert_{\eta=0}
    = \frac{\omega^2A\delta}{2}\left(\cos\omega t+ \sin\omega t \right),
\end{eqnarray}
so it oscillates having zero mean. The first-order correction contains both a mean component and a fluctuating one, $\tau^{\scriptscriptstyle (1)} = \overline{\tau^{\scriptscriptstyle (1)}}+\tau^{\scriptscriptstyle (1)\prime}$. The mean shear stress is:
\begin{eqnarray}\label{averaged-tangential-stress-first-order}
    \overline{\tau^{\scriptscriptstyle (1)}}
    =
    \left.\nu\partial_\eta  \overline{u_\xi^{\scriptscriptstyle (1)}}\right\vert_{\eta=0}
    =
    (\omega A)^2\sin(K\xi) \,\delta^2 F^{\prime\prime}(0),
\end{eqnarray}
where $F(\eta)$ is averaged in time dimensionless stream function that is calculated in Appendix, see (\ref{stream-function-exact}). Thus, to find the mean shear stress near the bottom, we need to compute $\delta^2 F^{\prime\prime}(0)=-T(\epsilon)$, where
\begin{eqnarray}\label{T-expression-analytical}
    T(\epsilon)
    =
    \frac{2\epsilon^3-\epsilon-\epsilon^2(1+2\epsilon)/ \epsilon^{\prime 2}+2\epsilon(1+\epsilon)\epsilon^{\prime 2}}
        {4\left(1+2\epsilon+2\epsilon^2\right)^2}
    +\\ \nonumber && \hskip-170pt +
    \frac{\epsilon( \epsilon-\epsilon^{\prime 2})}{4\epsilon^{\prime 2}}-\frac{\epsilon}{2(2+2\epsilon+\epsilon^2)},
\end{eqnarray}
where the dimensionless wave number $\epsilon=K\delta$ and  $\epsilon^{\prime 2}=\sqrt{\sqrt{4+\epsilon^4}-2}$.

\begin{figure}[ht]\center
\includegraphics[width=80mm]{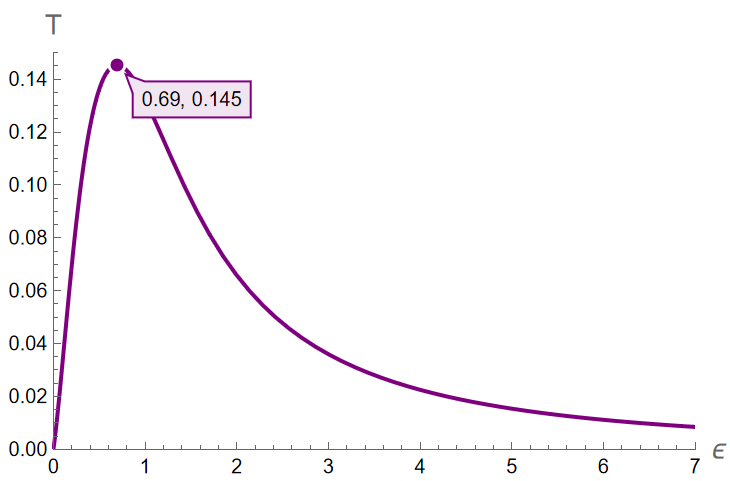}
\caption{The dependence of the mean shear stress $T$ on $\epsilon$, \eqref{T-expression-analytical}.}
\label{tangential-graph}
\includegraphics[width=80mm]{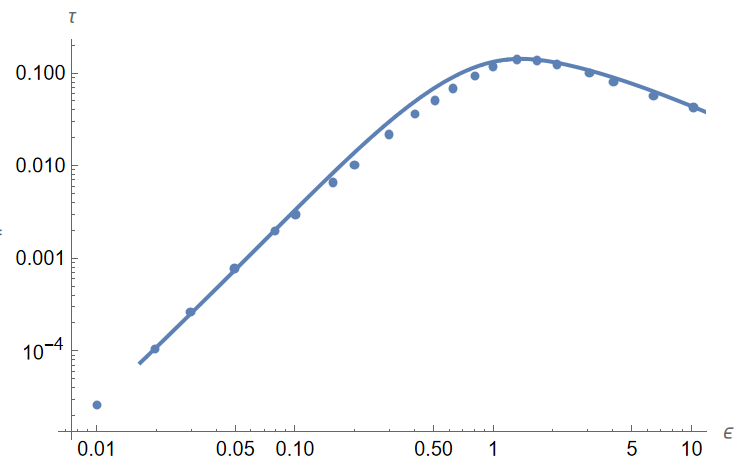}
\caption{Comparison of our dependence $\epsilon T(\epsilon)$ (solid line) with the results of Ref.~\onlinecite{uda1975solution} (dots) at selected values of $\epsilon$, double log scale.}
\label{uda-hino comparison}
\end{figure}

The value $T(\epsilon)$ is everywhere positive, its graph is shown in Figure \ref{tangential-graph}. Its asymptotic behaviour is:
\begin{eqnarray}\label{T-asymptotics}
    T(\epsilon)\approx\frac{\epsilon}{4},\,\ \epsilon\ll1; \qquad T(\epsilon)\approx\frac{1}{2\epsilon^2},\,\ \epsilon\gg1.
\end{eqnarray}
The shear stress has a single maximum at $\epsilon=\epsilon_c\approx0.69$, where  $T(\epsilon_c)\approx0.145$. Note that the expression for the mean shear stress was written in Ref.~\onlinecite[Eqs.(49)]{uda1975solution} without specifying the explicit dependence on $K$, and the behavior of the mean shear stress at large and small $\epsilon$ was not investigated. The graph of the mean shear stress versus $\epsilon$ is presented in Ref.~\onlinecite{uda1975solution} in Figure 13 on a log-log scale.  The position of the maximum corresponds to $\epsilon\approx1.3$, the value of function at this point is $\sim0.14$. Note that mean dimensionless shear stress obtained at Ref.~\onlinecite[Eqs.(49)]{uda1975solution} has the form $\epsilon T(\epsilon)$ in our notations. It can be checked that this function has the similar maximum point and demonstrate good agreement with Figure 13 in Ref.~\onlinecite{uda1975solution}, see Fig. \ref{uda-hino comparison}.

\section{Bed surface evolution and stability analysis}

Now consider the dynamics of the bottom formed by a sediment consistent of particles of size $d$. We assume that the sediment can be considered as a quasi-continuous medium with surface $z(t,x)=\overline{z}(t,x)+z^\prime(t,x)$, that has averaged over flow oscillations profile $\overline{z}(t,x)=h(t)\cos(Kx)$ used in the previous Section~\ref{sec:flow} for the boundary conditions and an oscillating part $z^\prime(t,x)$. There are several regimes of sediment transport in liquid \cite{marin2024cross,charru2013sand}. Here we will consider the case of bedload transport, in which only a few layers near the bottom surface move, see below Section~\ref{sec:applicability} for details. Thus the change of the surface form in time is maintained by the movement of the upper layer of the particles of thickness $\gtrsim d$ under the influence of the fluid flow \cite{charru2013sand}.
The evolution of the bottom shape $\partial_t z$ is determined by the surface particle flux $q$,
\begin{eqnarray}\label{continuity-equation}
    \partial_t z + \partial_x q = 0.
\end{eqnarray}
For the sediment could be characterized by a distinct boundary, the vertical velocity of particles $\sim \partial_t z$ should be much smaller than the horizontal one, $\partial_t z \ll v$. The surface flux can be estimated as $q\sim vh_\mathrm{m}$ where $h_\mathrm{m}$ is the thickness of the moving layer. As $\partial_xq\sim Kvh_\mathrm{m}$, we arrive to the condition $Kh_\mathrm{m}\ll1$, so  the thickness of moving layer $h_\mathrm{m}$ should be much smaller than the ripple length. In order we were able to consider the bottom form as static in Section~\ref{sec:flow}, the horizontal velocity $v$ of the particles should be small compared to the unperturbed velocity $u\sim\omega A$ of the fluid out of viscous boundary layer, $v\ll u$. The velocity of moving particle $v\sim u h_\mathrm{m}/\delta\gtrsim ud/\delta$, thus we arrive to the necessary condition
\begin{equation}\label{d-small-delta}
    d \ll \delta.
\end{equation}

One of the simplest approaches to describing the surface flux $q$ is to abandon to get inside the sand moving layer and to use empirical model in which the flux is determined by the tangential \textquotedblleft resulting stress\textquotedblright\,\ $\tilde{\tau}$ and can be represented in following power-law form \cite{ouriemi2009sediment}:
\begin{equation}\label{the-flux}
    q
    =
    c_q q_\ast \big\vert \tilde{\theta}\big\vert^{b-1}\tilde{\theta} ,
    \,\
    q_\ast=\frac{\tau_\ast d^2}{\nu},
    \,\
    \tilde{\theta}=\frac{\tilde{\tau}}{\tau_\ast},
    \,\
    \tau_\ast=(s-1)gd,
\end{equation}
where $s = \rho_s/\rho$ is the ratio of the particle density $\rho_s$ to the fluid density $\rho$.
As we consider laminar regime, the sand flux $q$ is measured in $q_\ast$ (\ref{the-flux}) which value can be represented as $\sim V_s d$, where $V_s=(s-1)gd^2/(18\nu)$ is the particle  settling velocity. The tangential \textquotedblleft resulting stress\textquotedblright\,\ $\tilde{\tau}$ is the shear stress $\tau$ subtracted by the contribution describing the process of sand grains rolling down an inclined surface under the influence of gravity:
\begin{eqnarray}\label{transport-particles}
    \tilde{\tau} = \tau - \mu\tau_\ast\partial_xz,
\end{eqnarray}
where $\mu$ is the dynamic friction coefficient \cite{fredsoe1974development}. In Ref.~\onlinecite{fredsoe1974development}, an estimate $\mu\sim0.1$ is given; the value $\mu=0.15$ was used in Ref.~\onlinecite{blondeaux1990sand}. The resulting dimensionless tangential stress (or resulting Shields number) $\tilde{\theta}$ in (\ref{the-flux}) should exceed some threshold value  $\theta_{th}=\tau_{th}/\tau_\ast$ \cite{shields1936application} in order to provide nonzero flux $q$. At the horizontal bed $\theta_{th}\approx0.12$ \cite{ouriemi2009sediment}. If we consider inclined plane, the value of the threshold stress depends on the angle and turns to zero at the angle of repose $\chi\approx30^\circ$ \cite{bagnold1973nature}. The angle slightly depends on the fluid viscosity and keeps the same order of magnitude with a multiple increase in particle diameter \cite{samadani2001angle}. The power-like dependence on $\tilde \theta$ in (\ref{the-flux}) is valid when the threshold is much exceeded, $|\tilde \theta|\gg \theta_{th}$. We assume the limit, so possible issues with the absence of threshold \cite{pahtz2020physics} are of no matter here. The exponent $b$ in (\ref{the-flux}) can be set empirically. In numerous experiments \cite{ouriemi2009sediment,grass1982bed} the value of $b$ for laminar and turbulent flows typically is in the range between $1.5$ and $3$. The prefactor $c_q$ in (\ref{the-flux}) takes into account the volume fraction of the bed, it  is moderate, $c_q\sim1$, e.g. $c_q\approx0.4$ in Ref.~\onlinecite[Eq.~(15)]{charru2002instability}). Below we show that values of both $b$ and $c_q$ do not effect the wavelength of ripples but have impact only on the characteristic time of the ripple formation.

However, the equation (\ref{the-flux}) does not take into account the temporal and spatial dispersion. The dispersion can be revealed if one consider the  internal dynamics of characteristics of the moving layer\cite{charru2006ripple}. The approach suggests that the flux $q\sim q_\ast \tilde{\theta}\cdot Nd^2 $, where $N$ is the number of moving particles per unit area which dynamics is governed by the dimensionless resulting tangential stress, see Ref.~\onlinecite[Eq.(3.10)]{charru2006ripple}, so $h_\mathrm{m}\sim Nd^3$. Taking into account that the shear stress $\tilde\tau \sim \nu u/\delta$ and $v\sim u(d/\delta)$, one can rewrite the flux $q\sim v\cdot h_\mathrm{m}$ in the form $q \sim (\tau_\ast d/\nu)\tilde\theta\cdot h_\mathrm{m}$. The characteristic time of the evolution of the layer thickness $h_{\mathrm m}$ and the flux saturation to the value (\ref{the-flux}) is  $T_{\mathrm{sat}} \sim h_\mathrm{m}/V_s$\cite{claudin2011transport}. The equation (\ref{the-flux}) is valid if the flow dynamics is slower than $1/T_{\mathrm{sat}}$. Below we show that we deal just with the opposite limit of flow oscillating fast compared to the saturation time that, in turn, is much faster than characteristic ripple formation timescale $t_0$ determined below in the text, so $\omega^{-1}\ll T_{\mathrm{sat}}\ll t_0$. In the limit, it is reasonable to assume that the layer thickness $h_{\mathrm m}$ does not depend on time, although its value is determined by the amplitude of the flow oscillations. The dynamics of the surface flux $q$ is determined solely by the dynamics of $v$, which instantly follows the flow velocity $u$ being governed solely by the viscous forces. Then equation (\ref{the-flux}) transforms to
\begin{equation}\label{the-flux-2}
    q
    =
    \widetilde c_q q_\ast \,
    \overline{\big\vert \tilde{\theta}\big\vert^{b-1}}\,
    \tilde{\theta},
\end{equation}
where the line above means averaging over oscillation. Here $\widetilde c_q$ is some constant which can be determined only empirically. It is important to note here, that the characteristic time of the ripples formation should be much longer than the saturation time $T_{\mathrm{sat}}$, otherwise the dynamics of the layer thickness $h_{\mathrm m}$ should be taken into account. To finalize this consideration, we return to the condition $Kh_\mathrm{m}\ll1$. As $\partial_x q \sim K q$ and $\tilde{c}_q\lesssim1$, the condition is
\begin{equation}\label{slow-crests-move}
    \overline{\vert\tilde\theta\vert^{b-1}}Kd \ll 1,
\end{equation}
in terms of the adopted model (\ref{the-flux}).

\begin{figure}[t]
\begin{minipage}[h]{1\linewidth}
        \begin{picture}(230,150)
            \put(0,0){\includegraphics[width=0.9\linewidth]{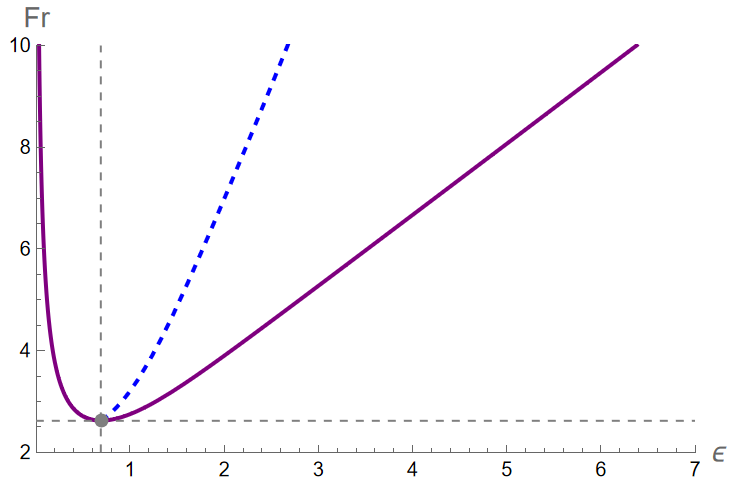}}
            \put(15,120){$\displaystyle {\mathrm{Fr}} \approx \frac{2}{\sqrt{\epsilon}}$}
            \put(90,120){\rotatebox{0}{$\displaystyle \epsilon_\ast \approx \Big(\frac{5{\mathrm {Fr}}^2}{16}\Big)^{1/3}$}}
            \put
            (150,90){$\displaystyle {\mathrm{Fr}} \approx \sqrt{2}\,\epsilon$}
            \put(150,20){$\displaystyle {\mathrm{Fr}_c} \approx 2.62$}
            \put(35,50){\rotatebox{90}{$\displaystyle {\epsilon_c} \approx 0.69$}}
        \end{picture}
        \caption{Marginal stability curve (purple solid line, \eqref{marginal-stability-curve}), as well as the relationship between ${\mathrm{Fr}}$ and the most unstable mode $\epsilon^*$ (blue dashed line , \eqref{Fr-unstable-eps-dependence}).}
        \label{stability-curve-and-maximum}
    \end{minipage}
\end{figure}

Now we proceed to find the averaged over the oscillations value of the flux $q$ in (\ref{continuity-equation}). The resulting Shields number $\tilde{\theta}$ contains large oscillatory component $\theta^{\scriptscriptstyle (0)}$ and small slowly varying in time one. It is just the oscillatory component that necessary exceeds the threshold value $\theta_{th}$ according with our assumptions. The separation is
\begin{eqnarray}\label{tangential-force} && \hskip-10pt
    \tilde{\theta}
    =
    \theta^{\scriptscriptstyle (0)} + Kh\theta^{\scriptscriptstyle (1)} -\mu{\partial_xz}
    \approx \theta^{\scriptscriptstyle (0)} + Kh\overline{\theta^{\scriptscriptstyle (1)}} -\mu\partial_x\overline{z}.
\end{eqnarray}
 Let's estimate oscillatory and slowly varying terms in \eqref{tangential-force}. The shear stress $\theta^{\scriptscriptstyle(0)}$ has only oscillating contribution that absolute value is $\sim(\omega^2A\delta/\tau_\ast)\gg\theta_{th}$. As the instantaneous values of bed curvature $\partial_xz^\prime$ can be moderate, the absolute value of the term $(-\mu\partial_xz^\prime)$ is much smaller that the $\theta^{\scriptscriptstyle(0)}$ one,  $\sim\mu\ll\omega^2A\delta/\tau_\ast$. The absolute value of $Kh\theta^{\scriptscriptstyle(1)\prime}$ is small due to the smallness of $Kh$. Thus the oscillatory contributions containing $\theta^{\scriptscriptstyle (1)\prime}$ and $\partial_xz^\prime$ are neglected compared to $\theta^{\scriptscriptstyle (0)}$. The last two terms in (\ref{tangential-force}) are slowly varying and are small compared to the absolute value of $\theta^{\scriptscriptstyle (0)}$ due to the smallness of $Kh$. Thus the averaged power of  $|\tilde{\theta}|$ in \eqref{the-flux-2} and \eqref{slow-crests-move} determines by the zero order $\theta^{\scriptscriptstyle(0)}$. The mean divergence of the particle  flux \eqref{the-flux-2}
 up to the first non-vanishing order in $Kh$ contains the divergence of the mean stress tensor and the gradient of the mean bottom profile $\partial_x\overline{z}$:
\begin{eqnarray}
    \overline{\partial_x q} =  Kh \,\tilde{c}_q q_\ast \overline{|\theta^{\scriptscriptstyle(0)}|^{b-1}}\left[ \partial_x \overline{\theta^{\scriptscriptstyle (1)}} +\mu
    K\cos(Kx)\right].
\end{eqnarray}
The average $\overline{|\theta^{\scriptscriptstyle(0)}|^{b-1}}$ is proportional to $\left(\omega^2A\delta/\tau_\ast\right)^{(b-1)} $ up to some numerical coefficient.
According to the definition of Shields number and the equation (\ref{averaged-tangential-stress-first-order}), $\partial_x\overline{\theta^{\scriptscriptstyle (1)}} = -(\omega A)^2K\cos(Kx)T(\epsilon)/\tau_\ast$. Using the expression for the mean shear stress (\ref{T-asymptotics}), we can determine the most unstable mode that describes the ripples. To do this, we average the continuity equation (\ref{continuity-equation}) over  
oscillations and obtain the increment of the growth rate of the crests:
 \begin{eqnarray}\label{increment-all-kdelta}
    \frac{\dot{h}}{h}
    =
    \frac{\gamma(\epsilon)}{t_0},
    \,\
    \gamma(\epsilon)
    =
    \epsilon^2\left( T(\epsilon)-\frac{1}{{\mathrm{Fr}}^2} \right),
    \\ \nonumber && \hskip-170pt
    \mathrm{Fr} = \frac{\omega A}{\sqrt{\mu\tau_\ast}},\,\ \frac{1}{t_0} = c_0q_\ast\left(\frac{\omega^2A\delta}{\tau_\ast}\right)^{b}\frac{A}{\delta^3},
\end{eqnarray}
where  $c_0$ is a product of $\tilde{c}_q$ and numerical coefficient before $\overline{|\theta^{\scriptscriptstyle(0)}|^{b-1}}$ thus it is of the order of unity, $\gamma$ is dimensionless crest growth rate, $\mathrm{Fr}$ is an analogue of the Froude number on scales of order the particle size (taking into account the dynamic friction coefficient $\mu$).  The ratio of the flux saturation time $T_{\mathrm{sat}}$ to the characteristic time of doubling the height of the crests $t_0$ should be small:
\begin{eqnarray}\label{slow-crest-growth}
    \frac{T_{\mathrm{sat}}}{t_0}\sim \left(\frac{d}{\delta}\right)^2
    \left(\frac{A}{\delta}\right)^{2(1-b)}
    \left(\mathrm{Fr}^2\mu\right)^{2b-1}\ll1.
\end{eqnarray}
The region of positive $\gamma(\epsilon)$ correspond to unstable modes which are of our interest. The mean shear stress $T(\epsilon)$ has a unique maximum $T(\epsilon_c) = 1/{\mathrm{Fr}}_c^2$ with ${\mathrm{Fr}}_c\approx2.62$, see Section~\ref{sec:flow}. Thus, the development of instability is possible when the Froude number is greater than its threshold value:
\begin{eqnarray}\label{Froude-critical}
    {\mathrm{Fr}} \geq {\mathrm{Fr}}_c.
\end{eqnarray}
Practically it means that for sufficiently small values $A$ of the fluid motion amplitude ripples are not form. Note that the numbers $\epsilon_c$ and ${\mathrm{Fr}}_c$ are universal because they are completely determined by the function $T$, whose analytical expression is given in (\ref{T-expression-analytical}). The purple line on the $(\epsilon,{\mathrm{Fr}})-$plane in Fig.~\ref{stability-curve-and-maximum} shows the marginal linear stability curve, defined by  the zero growth rate $\gamma(\epsilon) $ in \eqref{increment-all-kdelta}:
\begin{eqnarray}\label{marginal-stability-curve}
    \mathrm{Fr}=T(\epsilon)^{-1/2}.
\end{eqnarray}
The most unstable mode $\epsilon^*$ for a given ${\mathrm{Fr}}\geq {\mathrm{Fr}}_c$ is determined by the maximum of the increment, $\gamma^\prime(\epsilon^*)=0$. The dependence $\epsilon^*({\mathrm{Fr}})$ is determined by the relation
\begin{eqnarray}\label{Fr-unstable-eps-dependence}
    {\mathrm{Fr}} = \left({T(\epsilon^*)+\frac{\epsilon^*}{2}T^\prime(\epsilon^*)}\right)^{-1/2}.
\end{eqnarray}
This dependence is plotted by blue line against the background of the instability curve in Fig. \ref{stability-curve-and-maximum}.

Near the critical Froude number value ${\mathrm{Fr}}_c$, the width of the wavenumber range where modes are unstable is narrow, $\Delta\epsilon \approx 1.2 \sqrt{f}\ll1,\,\ f= ({\mathrm{Fr}}-{\mathrm{Fr}}_c)/{\mathrm{Fr}}_c$. Hence, the surface shape is a periodic structure with wavenumber $\epsilon^*$ that is close to the critical value $\epsilon_c$ as $\epsilon^*-\epsilon_c\approx 1.1 f$ during the ripple growth stage.

For large Froude number ${\mathrm{Fr}}\gg 1$, the width of the unstable region in $\epsilon$ grows linearly with the parameter due to the dependence (\ref{Froude-critical}) and the asymptotics (\ref{T-asymptotics}) for large $\epsilon$. At $\epsilon\gg1$, the dependence $\gamma(\epsilon)$ of the increment and the point of its maximum value can be approximated by
\begin{eqnarray}\label{gamma-large-Fr}
    \gamma(\epsilon)\approx \frac{1}{2}-\frac{5}{8\epsilon}-\frac{\epsilon^2}{{\mathrm{Fr}}^2},
    \qquad
    \epsilon^*\approx \left(\frac{5{\mathrm{Fr}}^2}{16}\right)^{1/3}.
\end{eqnarray}
The dependence $\gamma(\epsilon)$ near its maximum is quite weak, $ \gamma^{\prime\prime}(\epsilon_\ast) \sim 1/{\mathrm {Fr}}^2$. Thus, it is anticipated that ripples characterising by a broad spectrum should be observed in an experiment.

\section{Applicability of the theory}
\label{sec:applicability}

Let us formulate the conditions under which this theory of the ripples formation is applicable. As a result, we establish physical examples where the results are applicable. During the theory development, we have already demand that the flow oscillation amplitude should be small, see (\ref{small-KA-inequality}), the particle size should be smaller than the thickness of the viscous sublayer, see (\ref{d-small-delta}), the thickness of the moving particle layer should be small compared to the ripple wavelength, see (\ref{slow-crests-move}), and the ripples formation threshold should be overcome, see (\ref{Froude-critical}). Finally, the Shields number should be large.

One more condition should be added: the mean vertical velocity $\overline u_z\vert_{z\sim d}$ of the fluid at height of order of the particle size $d$ should be smaller than the  settling velocity $V_s$ defined after (\ref{transport-particles}) {so that we can use a bedload approximation}. Otherwise, particles will swept into volume. The mean horizontal velocity increases linearly with $z$ reaching its maximum $\sim KA^2\omega $ at $z\sim \delta$. Due to incompressibility, the mean vertical velocity increases as $z^2$. Thus, we arrive to the condition
\begin{equation}\label{bedload-transport-inequation}
    V_s > \overline u_z\big\vert_{z\sim d},
    \qquad
    \overline u_z\big\vert_{z\sim d} \sim KA \cdot \omega A \cdot (d/\delta)^2.
\end{equation}
 In order to our theory be applicable, the characteristic time of ripple formation $t_0$ should be much larger then the flux saturation time $T_{\mathrm{sat}}$, so the condition \eqref{slow-crest-growth} should be met. Furthermore, we need to take into account the phenomenon of spatial flux saturation\cite{charru2013sand}. The particle flux under the action of homogeneous and stationary flow over flat bed depends only on one parameter which is the tangential stress $\tau$. If the bed is not flat or the flow is not homogeneous, the flux does not locally adapt to the inhomogeneity. The characteristic spatial scale is of the order of $L_\mathrm{sat}\sim u T_{\operatorname{sat}}$. Now, if we consider oscillating flux with frequency $\omega$, the saturation length is determined by the minimum between the time of particle's relaxation and the period of oscillation, $L_\mathrm{sat}\sim u\cdot\operatorname{min}\left\{d/V_s,\omega^{-1} \right\}$\cite{claudin2011transport}. Suppression of the role of spatial dispersion by fast enough oscillations is common for particle dynamics, see e.g. its realization for plasma \cite{pitaevskii1981physical}. The theory we have developed does not take into account the spatial dispersion, that is valid when the saturation length be small compared to the ripple period:
\begin{eqnarray}\label{saturation-condition}
    KL_{\operatorname{sat}} \ll1.
\end{eqnarray}
Not all the requirement are independent. The required high value of the amplitude of Shields number oscillations is ensured by (\ref{Froude-critical}) and (\ref{small-KA-inequality}).  Let's introduce dimensionless frequency $\Omega=\omega d^2/(2\nu)$. If the threshold (\ref{Froude-critical}) is slightly exceeded, inequality (\ref{d-small-delta}) follows from (\ref{Froude-critical}) and (\ref{bedload-transport-inequation}):
\begin{eqnarray}\label{delta-to-d-slightly}
    \Omega<\left(9\mu\epsilon_c\mathrm{Fr}_c^2\right)^{-2}\approx0.02.
\end{eqnarray}
Here and further we put $\mu=0.15$ in calculations. If the Froude number much exceeds its critical value, so that asymptotics (\ref{gamma-large-Fr}) is correct, the conditions $\mathrm{Fr}\gtrsim\mathrm{Fr}_\mathrm{m}$ and (\ref{bedload-transport-inequation}) leads to the relation on $\delta/d$ that is stronger than~(\ref{d-small-delta}):
\begin{eqnarray}
\Omega<\left(6\mu\mathrm{Fr}^{8/3}_\mathrm{m}\right)^{-2}\approx2\cdot10^{-4}.
\end{eqnarray}
Before we proceed to elaborate the given inequalities, let us define Galileo number
\begin{equation}
    \mathrm{Ga}
    =
    \frac{(s-1)gd^3}{\nu^2}.
\end{equation}
It is the Reynolds number (up to a numerical coefficient) which characterizes the flow around depositing particle. In any case, the supposed laminar regime assumes \hbox{$\mathrm{Ga} < 1$}.

\paragraph{Slight excess of the threshold.} Suppose that the excess of the threshold is not very large, {$\left(\mathrm{Fr}/\mathrm{Fr}_c-1\right) \sim 1$.} Then the amplitude of the flow oscillations $A \approx \mathrm{Fr}_c \sqrt{\mu \tau_\ast}/\omega$ and the wavenumber of the ripples is $K\approx \epsilon_c/\delta$ according to (\ref{Froude-critical}). The condition (\ref{small-KA-inequality}) from one side, and conditions (\ref{slow-crests-move}),\eqref{slow-crest-growth} and (\ref{delta-to-d-slightly}) from the other side lead the dimensionless frequency $\Omega$ belongs to the interval (here and further we take $\mu=0.15$ in calculations):
\begin{eqnarray}\label{omega-range-near} && \hskip-20pt
    \frac{\mathrm{Ga}}{8}\ll \Omega \ll \operatorname{min}\left\{2\left(\frac{\mathrm{Ga}}{9}\right)^{\frac{b-1}{b}},\left(\frac{\mathrm{Ga}}{2}\right)^{\frac{b-1}{b}},0.024\right\}.
\end{eqnarray}
If the condition \eqref{omega-range-near} is met, the oscillation frequency large in a sense $\omega d/V_s \gg1$, see (\ref{app:C10}). Thus, one should indeed use the equation for surface flux (\ref{the-flux-2}) rather than (\ref{the-flux}).  Also, the condition \eqref{saturation-condition} is met, see Appendix \ref{sec:app:02}. As a result, our approach is applicable. We can obtain following constraint on $\mathrm{Ga}$ from \eqref{omega-range-near} that will be correct for all possible values of the exponent $b$ (see Appendix \ref{sec:app:02} for details):
\begin{eqnarray}
\label{Ga-constraint-near-threshold}
    \mathrm{Ga}\ll0.2.
\end{eqnarray}
Note that the upper limit of the frequency interval (\ref{omega-range-near}) strongly depends on power $b$. If $b$ is moderate ($b\leq4$ that is very common situation for the most part of experiment), the interval (\ref{omega-range-near}) includes several orders for at small enough but finite Galileo number (e.g., $\mathrm{Ga}\lesssim10^{-6}$) that is possible to reach in laboratory experiment as we can see further. If $b$ is large enough, the set (\ref{omega-range-near}) tends to relatively narrow interval
\begin{equation}
    0.12<\frac{\Omega}{\mathrm{Ga}}<\operatorname{min}\left\{\frac{1}{2},\frac{1}{4\mu\mathrm{Fr}_c^2},\frac{0.024}{\mathrm{Ga}}\right\}\approx0.24.
\end{equation}
Thus we will consider the case $b\leq4$.

Let us suggest parameters of experiment for the theory is applicable. First we try water as a fluid. Then the diameter of the particle with moderate density contrast $s-1\sim1$ should be $d\ll10\,\text{\textmu m}$ due to (\ref{Ga-constraint-near-threshold}). However, there are very few materials from which it is possible to make particles of this size. Now let's find particles and liquid for which inequality \eqref{Ga-constraint-near-threshold} will hold with a margin of at least 2–3 orders of magnitude. We keep the density contrast $s-1=0.25\sim1$ but set the particle size $d\sim30\,\text{\textmu m}$.
Then the fluid viscosity should be large enough, $\nu\gg0.1\,\text{cm}^2/\text{s}$, due to the condition (\ref{Ga-constraint-near-threshold}). If we take $\nu=1\,\text{cm}^2/\text{s}$ (Galileo number $\mathrm{Ga}\approx7\cdot10^{-6}$), then the frequency should be hold within the interval  $0.18\,\text{s}^{-1}\ll\omega\ll30\,\text{s}^{-1}$ for $b\leq 3$ and in the interval $0.18\,\text{s}^{-1}\ll\omega\ll12\,\text{s}^{-1}$ for $b\in(3,4)$. Let's choose $\omega=6\,\text{s}^{-1}$. Then $\delta\approx0.6\,\text{cm}$, $A\approx0.15\,\text{cm}$, $K^*\approx1.2\,\text{cm}^{-1}$, so the ripple wavelength $\Lambda^*\approx5.2\,\text{cm}$ and the maximum ripples amplitude $h_{max}\approx0.4\,\text{cm}$ due to the condition $K^\ast h < 0.5$. So, the Shields number is much larger than the threshold of particle movement, $\theta/\theta_{th}\sim30\gg1,$ and all other necessary criteria have been met:  $\overline{\vert\tilde{\theta}\vert^{b-1}}Kd\sim0.3\ll1$ (for $b=3$), $K^*A\sim0.2\ll1,\,\ d/\delta=0.005\ll1,$ $ \left.\overline{u}_z\right\vert_{z\sim d}/V_s\sim0.03<1$ ,  $\omega T_\mathrm{sat}\sim3\cdot10^3\gg1,\,\ T_\mathrm{sat}/t_0\sim2\cdot10^{-3}\ll1.$

\paragraph{Sufficient excess of the threshold.} Suppose that the threshold is much exceeded {so the asymptotic (\ref{gamma-large-Fr}) is correct, thus $\mathrm{Fr}\gg \mathrm{Fr}_c$}. The amplitude of the flow oscillations can be expressed via Froude number $A=\mathrm{Fr} \sqrt{\mu \tau_\ast}/\omega$ and the wave number of the most unstable mode $K^*=\epsilon^*(\mathrm{Fr})/\delta$ is given by (\ref{gamma-large-Fr}). The 
conditions (\ref{small-KA-inequality}), (\ref{slow-crests-move}) and (\ref{bedload-transport-inequation}) lead the Froude number $\mathrm{Fr}_\mathrm{m}$ belongs to the following set:
 \begin{eqnarray}\label{Froude-range-upper} && \hskip0pt
    \mathrm{Fr}_\mathrm{m}\ll \operatorname{min}\left\{ \frac{3\Omega^{\frac{3}{10}}}{\mathrm{Ga}^{\frac{3}{10}}},   \sqrt{\frac{\mathrm{Ga}}{\Omega}}\left(\frac{3.3}{\mathrm{Ga}\sqrt{\Omega}} \right)^{\frac{1}{b-\frac{1}{3}}}\right\},\\ \nonumber && \hskip0pt
    \mathrm{Fr}_\mathrm{m}\ll \operatorname{min}\left\{ \frac{1}{\Omega^{\frac{3}{16}}},\frac{1}{\sqrt{0.15\Omega}}\left(\frac{\mathrm{Ga}}{2}\right)^{\frac{b-1}{2b}}\right\}.
\end{eqnarray}
The condition (\ref{bedload-transport-inequation}) that limits the Froude number from above is much less strict than all the others. The dimensionless frequency $\Omega$ should be in the following range for the interval (\ref{Froude-range-upper}) to exist:
 \begin{eqnarray}\label{omega-range-upper} && \hskip-10pt
    \frac{\mathrm{Ga}}{0.5}\ll \frac{\Omega}{2} \ll \operatorname{min}\left\{10^{-4}, \frac{\left({\mathrm{Ga}}/{3.8}\right)^{\frac{b-1}{b}}}{8},\frac{\left({\mathrm{Ga}}/{2}\right)^{\frac{b-1}{b}}}{8}\right\}.
\end{eqnarray}
In this upper-critical limit, $\mathrm{Fr}\gg\mathrm{Fr}_\mathrm{c}$, the condition \eqref{saturation-condition} is also met similarly to the case of slightly exceeded threshold.
In turn, Galileo number $\mathrm{Ga}$ should be small enough for the range (\ref{omega-range-upper}) to exist and does not depend on $b$ for $b<3$ that is common situation in experiments (see Appendix (\ref{sec:app:02}) for details):
\begin{eqnarray}\label{Ga-constraint-upper-threshold}
    \mathrm{Ga}\ll10^{-4}.
\end{eqnarray}
This constraint turns out to be much stronger then for the near-threshold limit, (\ref{Ga-constraint-near-threshold}), because in this case there are more constraints with \textquotedblleft much larger\textquotedblright\,\ sign than in slight excess case. Thus we should choose $\mathrm{Ga}$ several orders of magnitude smaller than its upper limit in (\ref{Ga-constraint-upper-threshold}) for the intervals of acceptable $\omega$ and $A$ to exist.

Let us suggest parameters of experiment for the theory is applicable. If we take particles with moderate density contrast $s-1\sim1$ and diameter $d\sim30\mu\text{m}$, the fluid viscosity should be large enough to match (\ref{Ga-constraint-upper-threshold}): $\nu\gg1\text{cm}^2/\text{s}$. Therefore let us keep the density contrast $s-1=0.05$ and take $\nu\sim10\text{cm}^2/\text{s}$. Then Galileo number is $\mathrm{Ga}\approx10^{-8}$, the frequency should be hold in the interval $0.1\,\text{s}^{-1}\ll\omega\ll1.3\,\text{s}^{-1}
$ for $b=3$ and in larger interval for $b<3$. For example, the interval is $0.1\,\text{s}^{-1}\ll\omega\ll5\,\text{s}^{-1}$ for $b=2.5$. Let us choose $\omega=0.7\,\text{s}^{-1}$. Then $\delta\approx5\,\text{cm}$, $A\approx1\,\text{cm}$, $K^*\approx0.4\,\text{cm}^{-1}$, so the corresponding ripple wavelength $\Lambda^*\approx16\,\text{cm}$ and the maximum ripple amplitude $h_{max}\approx1.3\,\text{cm}$ due to the condition $K^\ast h < 0.5$. {So, the Shields number is much larger than the threshold of particle movement, $\theta/\theta_{th}\sim160\gg1,$} and all other necessary criteria have been met:  $\overline{\vert\tilde{\theta}\vert^{b-1}}Kd\sim5\cdot10^{-5}\ll1$ (for $b=2.5$), $K^*A=0.4\ll1,\,\ d/\delta=6\cdot10^{-4}\ll1,\,\  \left.\overline{u}_z\right\vert_{z\sim d}/V_s\sim0.03\ll1$, $\omega T_\mathrm{sat}\sim10^5\gg1,\,\ T_\mathrm{sat}/t_0\sim6\cdot10^{-3}\ll1.$

\section{Conclusion}

A theory is presented that allows one to analytically determine the ripple wavelength on the bottom surface formed by small identical particles as a function of the external parameters of the problem. It was assumed the formation is initiated by an imposed large-scale oscillating flow with zero mean. The theory works for sufficiently small particles ($d\ll\delta$) forming a bottom of low steepness $Kh\ll1$, as well as for a fluid oscillation amplitude small compared to the ripple wavelength $AK\ll1$. Furthermore, the layer of moving particles is assumed to be thin, see \eqref{slow-crests-move}.

In this regime, an analytical expression for the mean bottom shear stress was obtained for arbitrary dimensionless wave number $\epsilon$ at \eqref{T-expression-analytical}. Based on this result, the analytical dependence of the growth increment of unstable modes of the bottom configuration on the ripple wave number $K$ at arbitrary value of Froude number is determined at \eqref{increment-all-kdelta}. The Froude number $\mathrm{Fr}$ should exceed its critical value $\mathrm{Fr}_c$ \eqref{Froude-critical} in order the instability develops. The marginal stability curve and the most unstable mode dependence on $\mathrm{Fr}$ are obtained and presented at Fig.~\eqref{stability-curve-and-maximum}. The range of unstable mode is narrow for slight excess of $\mathrm{Fr}_c$ and is wide as $\sim \mathrm{Fr}$ if the critical value $\mathrm{Fr}_c$ is much exceeded.  It also follows from the presented derivation, that the chosen power-like dependence (\ref{the-flux}) of surface flux upon the tangent stress can be substitute by some other monotonically but not too fast growing function without changing the qualitative conjectures of our investigation.

Let's compare our results to the results in articles Refs.~\onlinecite{blondeaux1990sand,vittori2024prediction} where the initial stage of ripples growth is considered, so $Kh\ll1$. The most part of graphs and diagrams, e.g., neutral stability curve $F_d(K\delta)$ where $F_d=\mathrm{Fr}\sqrt{\mu}$ was introduced as Froude particle number, dispersion relation $\gamma(K\delta)$, dependence of critical $F_{d,c}$ on $A/\delta$ (at fixed combination $Ad/\delta^2$), are plotted at the parameters range $A/\delta\gg1,\,\ d/\delta\sim1,\,\ KA\gtrsim1$ and $Kh\ll1$.
The mentioned above curves were plotted only for large $Ad/\delta^2>20$. The asymptotic behavior at small amplitudes ($KA\ll1, A/\delta\ll1$) is not represented.
The considered in this work range $KA\ll1,\,\ d/\delta\ll1,\,\ A/\delta\ll1$ (that means $K\delta\sim1$), $Kh\ll1$ is not investigated in Refs.~\onlinecite{blondeaux1990sand,blondeaux2015theoretical,vittori2024prediction} and in other articles of these authors.
Seemingly the most closed set of parameters can be found in Ref.~\onlinecite[Fig.~9]{blondeaux1990sand} and Ref.~\onlinecite[Fig.~12]{vittori2024prediction}. In Fig.~9, the critical value of the particle Froude number $F_{d,c}$ increases as $A/\delta$ decreases at constant large $Ad/\delta^2$. It is unclear from the graph how the dependence $F_{d,c}(A/\delta)$ behaves at lower $Ad/\delta^2$ values. According to our theory, this curve tends to some finite value $F_{d,c}$ when $A/\delta$ tends to zero for small enough $Ad/\delta^2$. This value $F_{d,c}$ should be equal to $\mathrm{Fr}_c\sqrt{\mu}\approx1$ that is smaller than all obtained values of $F_d$ at the Fig.~9 of Ref.~\onlinecite{blondeaux1990sand}. Thus, the results of our work complement the results Ref.~\onlinecite{blondeaux1990sand}, Ref.~\onlinecite{vittori2024prediction}.

A criterion on the particle characteristics (size and density) and fluid properties (density and kinematic viscosity) for which the developed theory is applicable are obtained. This condition is expressed in terms of Galileo number $\mathrm{Ga}$. Even for slight excess of $\mathrm{Fr}_c$ Galileo number should be small and with an increase of Froude number it diminishes and remains independent on exponent $b$ \eqref{the-flux} for not large enough values ($b<3$) for laminar regime that is of our consideration.
The range of acceptable values of $\omega$ and $A$ depends on material properties of liquid and particles and on exponent $b$ that characteristic values are $b<4$. An example of typical values of fluid and particle parameters for which the described analytical theory is applicable is given in the Section~\ref{sec:applicability}. An experiment having the parameters set closest to the applicability region is Ref.~\onlinecite{honji1980flows}, but the set is still not within the region. Firstly, $KA=2\pi\cdot5.5\text{cm}/8\text{cm}\sim 4$, so the approximation \eqref{small-KA-inequality} is inapplicable, and secondly, condition (\ref{Ga-constraint-near-threshold}) in a more precise formulation for the parameters of the conducted experiment ($\nu=1.2\text{cm}^2/\text{s},\,\ d=0.028\text{cm},\,\ s=2.43$, so $\mathrm{Ga}\approx0.02$) is not performed with a sufficient margin. However, we have showed that the require conditions for our theory to be applicable can be achieved in an experiment.

\section{Acknowledgments}
The part devoted for the general theory was carried out in Landau ITP and was supported by the Russian Science Foundation, Grant No. 23-72-30006. The inverstigation of the applicability of the theory was supported by the Basic research program of HSE, Project No. HSE-BR-2025-57.

\appendix
\section{Flow over a wavy solid bottom}\label{sec:app:00}
We determine what flow forms in the case $KA\ll1$. As $u_y=0$, the fluid flow can be described in terms of the stream function $\psi$:
\begin{eqnarray}
    u_x = \partial_z \psi, \qquad u_z = -\partial_x \psi.
\end{eqnarray}
The equation for vorticity $\varpi= \left(\operatorname{rot} \bm{u}\right)_y = \Delta\psi = (\partial_x^2+\partial_z^2)\psi$ is:
\begin{eqnarray}\label{vorticity_eq_append}
    \partial_t {\varpi} + \left(\bm{u}, \nabla\right) {\varpi}
    =  \nu \Delta {\varpi}.
\end{eqnarray}
Expand the stream function and velocity components in the small parameter $Kh\ll 1$:
\begin{eqnarray}\label{psi-expansion}
    \psi &\approx& \psi^{\scriptscriptstyle (0)} + Kh \psi^{\scriptscriptstyle (1)} + ...\\
    \label{u-expansion_append}
    u_j &=& u_j^{\scriptscriptstyle (0)} + Kh u_j^{\scriptscriptstyle (1)} + ...
\end{eqnarray}
To the leading order in $Kh$, when the bottom is flat, the flow is horizontally homogeneous, so the equation for the stream function (that is actually vorticity equation on $\Delta\psi$) becomes linear:
\begin{eqnarray}\label{psi0-eq}
    \left(\partial_t-\nu\Delta\right)\Delta\psi^{\scriptscriptstyle (0)}(t,z)=0.
\end{eqnarray}
The expression for the stream function will have the following form:
\begin{eqnarray}
    \psi^{\scriptscriptstyle (0)}(t,z)
    =
    \omega A \mathrm{Re}\left\{ ie^{-i\omega t}f_0(z) \right\},\\ \nonumber && \hskip-130pt f_0(z) = z + \frac{e^{-\kappa z}}{\kappa} ,\,\ \kappa=\frac{1-i}{\delta}.
\end{eqnarray}
Now consider the first order in $Kh$. Here, the bottom roughness already influences the flow character. For further solution, it will be convenient to move to curvilinear coordinates $(\xi,\eta)$ by conformal mapping in which the bottom becomes flat:
\begin{eqnarray}\label{conf-transform_append}
    \xi &=& x+h e^{-Kz}\sin (K x);\\ \nonumber
    \eta &=& z - h e^{-Kz}\cos (K x).
\end{eqnarray}
Under that mapping (\ref{conf-transform_append}), the action of the Laplace operator remains invariant up to the Jacobian:
\begin{eqnarray}
    \Delta = J\Delta_{c},\qquad J = \operatorname{det} \frac{\partial(\xi,\eta)}{\partial(x,z)} \approx 1 + KhJ_1,\\ \nonumber && \hskip-190pt J_1\approx2 e^{-K\eta} \cos(K\xi), \qquad \Delta_{c}=\partial_\xi^2+\partial_\eta^2.
\end{eqnarray}
The oscillating part of the stream function $\psi^{\prime}(t,x,z)$ of up to the first order accuracy is written as:
\begin{eqnarray}\label{psi-curve-expansion}
    \psi^{\prime}(t,x,z)
    =
    \psi^{\scriptscriptstyle (0)}(t,\eta)
    +
    Kh\psi^{\scriptscriptstyle (1)\prime}(t,\xi,\eta).
\end{eqnarray}
Note that the corrections $\psi^{\scriptscriptstyle (1)}(t,x,z)$ from (\ref{psi-expansion}) and $\psi^{\scriptscriptstyle (1)\prime}(t,\xi,\eta)$ from (\ref{psi-curve-expansion}) differ because they depend on different coordinates. Therefore, the correction $\psi^{\scriptscriptstyle (1)\prime}(t,\xi,\eta)$, besides the contribution equal to $\psi^{\scriptscriptstyle (1)}(t,x,z)$, will also contain the difference $\psi^{\scriptscriptstyle (0)}(t,\eta)-\psi^{\scriptscriptstyle (0)}(t,z)$, which is nonzero due to the bottom curvature. Hereafter, we assume that all stream functions are written in terms of the coordinates $(\xi,\eta)$. In the considered limit $KA\ll1$, only the interaction of the unperturbed flow with the weakly curved bottom affects the oscillatory term in the first order in $Kh$, so the equation for $\psi^{\scriptscriptstyle (1)\prime}$ will contain only linear terms. The equation of the form (\ref{vorticity_eq_append}), written for the oscillatory part of the stream function $\psi^{\prime}$ in curvilinear coordinates, to first order will be:
\begin{equation}\label{psi0and1-eq_append}
    \partial_t\Delta_{c}(\psi^{\scriptscriptstyle (0)}+Kh\psi^{\scriptscriptstyle (1)\prime})=\nu\Delta_{c}(J\Delta_{c}(\psi^{\scriptscriptstyle (0)}+Kh\psi^{\scriptscriptstyle (1)\prime})).
\end{equation}
Keeping only the first order in $Kh$ in the difference of equations (\ref{psi0and1-eq_append}) and (\ref{psi0-eq}), we obtain:
\begin{eqnarray}\label{fluct_eq_final} && \hskip-0pt
    \left(\partial_t -\nu\Delta_{c}\right) \left(\Delta_{c} \psi^{\scriptscriptstyle (1)\prime}\right) = \\ \nonumber && \hskip-20pt =
    2\nu e^{-K\eta}\cos(K\xi) \left(\partial^4_\eta \psi^{\scriptscriptstyle (0)} - 2K\partial_\eta^3\psi^{\scriptscriptstyle (0)}\right).
\end{eqnarray}
Let us solve the equation for fluctuations (\ref{fluct_eq_final}) for arbitrary $\epsilon$.
The boundary conditions near the bottom are zero: $\partial_{\xi,\eta}\left.\psi^{\scriptscriptstyle (1)\prime}\right\vert_{\eta=0}=0$. Far from the bottom ($\eta\to D$), there should be no growing solutions, so the expression for the fluctuating part $\psi^{\scriptscriptstyle (1)\prime}$ will contain only decaying exponentials. The result is:
\begin{eqnarray}
    \psi^{\scriptscriptstyle (1)\prime} = \frac{\omega A}{K} \cos(K\xi) \mathrm{Re}\left\{ {ie^{-i\omega t}}f_1(\eta) \right\}, \\ \nonumber && \hskip-170pt
    f_1(\eta) = \left(1-\frac{K+\Gamma}{\kappa} \right)e^{-K\eta}+\frac{K+\Gamma}{\kappa}e^{-\Gamma\eta} -e^{-(\kappa+K)\eta},\\ \nonumber && \hskip-153pt \Gamma=\sqrt{\kappa^2+K^2}.
\end{eqnarray}
The complex quantity $\Gamma$ is defined here such that its real part is positive.

The equation for the mean flow will have the following form (see Appendix \ref{sec:app:00} for details):
\begin{eqnarray}\label{mean_psi_eq} && \hskip-20pt
    \nu\Delta_{c}^2\overline{\psi^{\scriptscriptstyle (1)}} = \langle \partial_\eta\psi^{\scriptscriptstyle (0)} \partial_\xi \Delta_{c}\psi^{\scriptscriptstyle (1)\prime}\rangle- \langle \partial_\eta^3\psi^{\scriptscriptstyle (0)} \partial_\xi \psi^{\scriptscriptstyle (1)\prime}\rangle  -\\ \nonumber && \hskip17pt
    -2K\sin(K\xi){e^{-K\eta}} \langle\partial_\eta \psi^{\scriptscriptstyle (0)} \partial_\eta^2\psi^{\scriptscriptstyle (0)}\rangle.
\end{eqnarray}
We explicitly compute the pairwise averages on the right-hand side. One can notice that each term on the right-hand side is proportional to $\sin(K\xi)$. We non-dimensionalize the mean component by introducing a new function $\overline{\psi^{\scriptscriptstyle (1)}} = 2\omega A^2\sin(K\xi) F(\eta)$. After averaging the terms on the right-hand side over time, each of which is a pair product of oscillating functions, we obtain:
\begin{eqnarray}\label{psi-eq-kdelta-form}
    \left(\partial_\eta^4 - 2K^2\partial_\eta^2 +K^4\right)F(\eta)\delta^2 =
    \\[10pt]\nonumber  && \hskip-120pt
    =\frac{1}{4}\big[ \frac{d^3f^*_0(\eta)}{d\eta^3}f_1(\eta) -2Ke^{-K\eta}\frac{df_0(\eta)}{d\eta}\frac{d^2f^*_0(\eta)}{d\eta^2}-\\ \nonumber && \hskip-100pt -\frac{df_0^*(\eta)}{d\eta}\left( \frac{d^2f_1(\eta)}{d\eta^2}-K^2f_1(\eta)\right) +c.c.\big].
\end{eqnarray}
After combining like terms, the right-hand side will have the form of the real part of exponentials with exponents $(-K-\kappa)\eta$, $(-\Gamma\eta)$, $(-\Gamma-\kappa)\eta$ and corresponding pre-exponentials. Therefore, the right-hand side of (\ref{psi-eq-kdelta-form}) is the sum of three terms, each having the form $e^{-\alpha_i \eta/\delta}\left(A_i \cos(\beta_i \eta/\delta)+B_i\sin(\beta_i \eta/\delta)\right)$, $i=\overline{1,3}$. Explicit expressions for the coefficients $\alpha_i,\beta_i,A_i,B_i$ are following ($\epsilon^{\prime 2}=\sqrt{\sqrt{4+\epsilon^4}-2}$):
\begin{eqnarray}&& \hskip-25pt
    \alpha_1 = 1+\epsilon,\,\ \beta_1=1,\,\ A_1 = -\frac{\epsilon+\epsilon^{\prime 2}}{2};\\ && \hskip-25pt
    B_1 = \frac{\epsilon+\epsilon^2/\epsilon^{\prime 2}}{2},\,\ \alpha_2 = \frac{\epsilon^2+\epsilon^{\prime 4}}{2\epsilon^{\prime 2}},\,\ \beta_2= \frac{\epsilon^2-\epsilon^{\prime 4}}{2\epsilon^{\prime 2}};\\ && \hskip-25pt
    \alpha_3 = 1+\frac{\epsilon^2+\epsilon^{\prime 4}}{2\epsilon^{\prime 2}},\,\ \beta_3= 1-\frac{\epsilon^2-\epsilon^{\prime 4}}{2\epsilon^{\prime 2}};\\ && \hskip-25pt
    A_2 = A_1,\,\ B_2=-B_1,\,\ A_3=-2A_1,\,\ B_3=-2B_1.
\end{eqnarray}
Considering zero boundary conditions at the bottom $\langle u^{(1)}_\xi\rangle\vert_{\eta=0} = \langle u^{(1)}_\eta\rangle\vert_{\eta=0} =0$, as well as the absence of growing solutions as $\eta\to\infty$, the function $F$, which determines the stream function of the mean flow, will contain biharmonic contributions as well as oscillatory solutions with damping:
\begin{eqnarray}\nonumber
    F(\eta) = -e^{-K\eta}\sum\limits_{i=1}^3 Q_i+\frac{\eta}{\delta}e^{-K\eta}\sum\limits_{i=1}^3\left((\alpha_i-\epsilon)Q_i-\beta_iP_i\right)+\\ \label{stream-function-exact} && \hskip-227pt +\sum\limits_{i=1}^3 e^{-\alpha_i\eta/\delta}\left[Q_i\cos\left(\beta_i \frac{\eta}{\delta}\right) + P_i\sin\left(\beta_i \frac{\eta}{\delta}\right)\right],
\end{eqnarray}
where $\epsilon=K\delta$. The coefficients $Q_i$ and $P_i$ are determined by the frequencies and decrements from the right-hand side of (\ref{psi-eq-kdelta-form}), and their explicit form is following:
\begin{eqnarray}
    Q_i &=& \frac{A_i\left(\zeta_i^2-4\alpha_i^2\beta_i^2\right)+4B_i\alpha_i\beta_i\zeta_i}{\left(\zeta_i^2+4\alpha_i^2\beta^2_i\right)^2};\\
    P_i &=& \frac{B_i\left(\zeta_i^2-4\alpha_i^2\beta_i^2\right)-4A_i\alpha_i\beta_i\zeta_i}{\left(\zeta_i^2+4\alpha_i^2\beta^2_i\right)^2};\\ \nonumber && \hskip0pt
    \zeta_i = \alpha_i^2-\beta^2_i-\epsilon^2,\,\ i=\overline{1,3}.
\end{eqnarray}

Let us compare with the results for mean stream function and velocity already obtained in earlier works. For small $\epsilon$, from the expression for the stream function (\ref{stream-function-exact}) in the region $\eta\gtrsim1/K$, the previously obtained expressions for the stream function \cite[Eq.(3.14)]{lyne1971unsteady} and the mean horizontal velocity component \cite[Eq.(3.15)]{lyne1971unsteady} follow, and in the region $\eta\ll1/K$ -- the expressions for the stream function \cite[Eq.(3.12)]{lyne1971unsteady} and the mean horizontal velocity \cite[Eq.(3.13)]{lyne1971unsteady}. For large $\epsilon\gg1$, from (\ref{stream-function-exact}) follow the expressions for the stream function \cite[Eq.(3.10)]{lyne1971unsteady} and the mean horizontal velocity component \cite[Eq.(3.11)]{lyne1971unsteady}. Note that the dependence of the mean flow stream function on coordinates without specifying the explicit dependence of the coefficients on $K$ is given in \cite[Eq.(3.9)]{lyne1971unsteady}; however, later such a dependence was explicitly presented in \cite[Eqs.(34-35)]{uda1975solution}. Also, in \cite{uda1975solution}, an expression for the mean shear stress was written down, \cite[Eq.(49)]{uda1975solution}. The work \cite{duck1978oscillatory} also contains references to the coefficients in the expression for the mean stream function and the whole expression for the steady part of the stream function written without bringing similar terms and without explicitly highlighting the real part, see \cite[Eqs.(A5-A9)]{duck1978oscillatory}.

\section{Verification of applicability boundaries}\label{sec:app:02}
\paragraph{If the threshold is slightly exceeded,} $\left(\mathrm{Fr}/\mathrm{Fr}_c-1\right)\sim1$, the ripple wave number takes the value   $\epsilon^*\approx\epsilon_c$, i.e., $K^*\approx \epsilon_c/\delta$, and the fluid motion amplitude is determined by ${\mathrm{Fr}}_c$: $A\approx\mathrm{Fr}_c \sqrt{\mu\tau_\ast}/\omega$. Therefore the left hand side of the condition (\ref{small-KA-inequality}) takes the form
\begin{eqnarray}
    K^*A\approx\frac{\epsilon_c}{\delta} \mathrm{Fr}_c\frac{\sqrt{\mu\tau_\ast}}{\omega}=\epsilon_c\mathrm{Fr}_c\sqrt{\frac{\mu\mathrm{Ga}}{4\Omega}}.
\end{eqnarray}
Thus the condition (\ref{small-KA-inequality}) is
\begin{eqnarray}
    \Omega \gg \frac{\mu\epsilon_c^2\mathrm{Fr}_c^2}{4}\mathrm{Ga}.
\end{eqnarray}
The condition (\ref{bedload-transport-inequation}) will have following form:
\begin{eqnarray}
    \frac{\tau_\ast}{9d}>K^*A^2\omega^2.
\end{eqnarray}
Using expressions for $A$ and $K^*$, in the limit $\mathrm{Fr}\approx\mathrm{Fr}_c$ we will have
\begin{eqnarray}
    \frac{\delta}{d}>9\mu\epsilon_c\mathrm{Fr}_c^2\approx6.3.
\end{eqnarray}
In terms of $\Omega$ we will have
\begin{eqnarray}
    \Omega<\frac{1}{81\mu^2\epsilon_c^2\mathrm{Fr}^4_c}.
\end{eqnarray}
Furthermore, in this limit we have
\begin{eqnarray}\label{tilde-theta-form}
    \tilde{\theta}\approx \frac{\omega^2A\delta}{\tau_\ast} =2\mathrm{Fr}_c \sqrt{\frac{\mu\Omega}{\mathrm{Ga}}}.
\end{eqnarray}
The condition (\ref{slow-crests-move}) has following form in the limit $\mathrm{Fr}\approx\mathrm{Fr}_c$:
\begin{eqnarray}
    \tilde{\theta}^{b-1}Kd=\epsilon_c\left(\frac{4\mu\mathrm{Fr}_c^2}{\mathrm{Ga}}\right)^{(b-1)/2}\Omega^{b/2}\ll1.
\end{eqnarray}
The condition \eqref{slow-crest-growth} will have form
\begin{eqnarray}
    \Omega\ll\frac{1}{\mathrm{Fr}_c^2\mu}\left(\frac{\mathrm{Ga}}{2}\right)^{\frac{b-1}{b}}.
\end{eqnarray}
So dimensionless frequency is limited by following conditions:
\begin{eqnarray}\label{omega-interval-slight-excess}
    \Omega \gg \frac{\mu\epsilon_c^2\mathrm{Fr}_c^2}{4}\mathrm{Ga},
    \\ \nonumber && \hskip-70pt \Omega\ll\operatorname{min}\left\{\epsilon_c^{-2/b} \left(\frac{\mathrm{Ga}}{4\mu\mathrm{Fr}_c^2} \right)^{1-1/b},\left(\frac{\mathrm{Ga}}{2}\right)^{\frac{b-1}{b}},\frac{1}{81\mu^2\epsilon_c^2\mathrm{Fr}^4_c}\right\}.
\end{eqnarray}
The expression \eqref{saturation-condition} has the form
\begin{eqnarray}\label{calc-saturation-condition}
    KL_{\operatorname{sat}}= \frac{Ku}{\omega}\operatorname{min}\left\{1,\frac{\omega d}{V_s}\right\}\sim KA\frac{d}{\delta}\operatorname{min}\left\{1,\frac{6\Omega}{\mathrm{Ga}}\right\}.
\end{eqnarray}
According to inequality \eqref{omega-interval-slight-excess}, we can obtain that the criterion \eqref{saturation-condition} is met:
\begin{eqnarray}\label{app:C10}
    \frac{6\Omega}{\mathrm{Ga}}\gg1,\,\ KL_{\operatorname{sat}} = KA\frac{d}{\delta}\ll1.
\end{eqnarray}
The Galileo number should be:
\begin{eqnarray}\nonumber
    \mathrm{Ga}\ll \operatorname{min}\left\{ \frac{4}{81\mu^3\epsilon_c^4\mathrm{Fr}_c^6}, 
    \frac{4\mu\mathrm{Fr}_c^2}{\epsilon_c^2\left(\mu^2\epsilon_c^2\mathrm{Fr}_c^4\right)^{b}},\frac{2^{b+1}}{\left(\mu\mathrm{Fr}_c^2\epsilon_c\right)^{2b}}  \right\}\approx \\  && \hskip-193pt \approx\operatorname{min}\left\{0.2,\,\ 8\cdot2^b,\,\ 2\cdot4^{b}\right\}.
\end{eqnarray}
 For all positive exponent $b$ the first number in the right hand side is smaller than the second one, so the condition is
\begin{eqnarray}
    \mathrm{Ga}\ll0.2.
\end{eqnarray}

\bigskip
\paragraph{Upper-critical limit}, $\mathrm{Fr}\gg \mathrm{Fr}_c$, is in our further consideration. The amplitude of fluid motion is definitely connected with the Froude number $A=\mathrm{Fr}\sqrt{\mu\tau_\ast}/\omega$.
 In order for the approximation (\ref{gamma-large-Fr}) to be correct, Froude number should be larger than $\mathrm{Fr}_\mathrm{m}\approx5$. So the condition (\ref{Froude-critical}) has form
\begin{eqnarray}\label{upper-critical-ampl-Fr}
    \mathrm{Fr}\gtrsim\mathrm{Fr}_\mathrm{m}\gg \mathrm{Fr}_c,\,\ .
\end{eqnarray}
Let's take further $\mathrm{Fr}\approx\mathrm{Fr}_\mathrm{m}$. Far from the threshold the wave number $K^*$ is determined by (\ref{gamma-large-Fr}) thus the condition (\ref{small-KA-inequality}) leads to the relation
\begin{eqnarray}
    K^* A=\epsilon^* \frac{A}{\delta}\approx \frac{5^{1/3}\mathrm{Fr}^{5/3}_\mathrm{m}}{2^{7/3}}\sqrt{\frac{\mu\mathrm{Ga}}{\Omega}}\ll1.
\end{eqnarray}
It can be rewritten in terms of Froude number:
\begin{eqnarray}\label{upper-critical-ampl-KA}
    \mathrm{Fr}_\mathrm{m}\ll\frac{2^{7/5}}{5^{1/5}}\left(\frac{\Omega}{\mu\mathrm{Ga}} \right)^{3/10}.
\end{eqnarray}
The condition for bedload regime (\ref{bedload-transport-inequation}) is
\begin{eqnarray}
    \frac{\tau_\ast}{9d}> K^*A^2\omega^2,
\end{eqnarray}
and has following form in terms of $\mathrm{Fr}$:
\begin{eqnarray}\label{upper-critical-ampl-bedload}
    \mathrm{Fr}_\mathrm{m}< \frac{\sqrt{2}}{5^{1/8}3^{3/4}\mu^{3/8}\Omega^{3/16}}.
\end{eqnarray}
The resulting Shields number $\tilde{\theta}$ has similar to (\ref{tilde-theta-form}) form. Thus the condition (\ref{slow-crests-move}) is
\begin{eqnarray}
    \left(2\mathrm{Fr}_\mathrm{m}\sqrt{\frac{\mu\Omega}{\mathrm{Ga}}} \right)^{b-1}\frac{5^{1/3}\mathrm{Fr}_\mathrm{m}^{2/3}\Omega}{2^{4/3}}\ll1.
\end{eqnarray}
It has following form in terms of Froude number:
\begin{eqnarray}\label{upper-slow-crests-move}
    \mathrm{Fr}_\mathrm{m}\ll\frac{1}{2}\sqrt{\frac{\mathrm{Ga}}{\mu\Omega}}\left(\frac{64\mu}{5\mathrm{Ga}\sqrt{\Omega}}\right)^{1/(3b-1)}.
\end{eqnarray}
The condition \eqref{slow-crest-growth} will have form
\begin{eqnarray}\label{upper-slow-crest-growth}
    \mathrm{Fr}_\mathrm{m}\ll\frac{1}{\sqrt{\mu\Omega}}\left(\frac{\mathrm{Ga}}{2}\right)^{\frac{b-1}{2b}}.
\end{eqnarray}
So Froude number $\mathrm{Fr}_\mathrm{m}$ should match  conditions \eqref{upper-critical-ampl-KA},\eqref{upper-critical-ampl-bedload},\eqref{upper-slow-crests-move},\eqref{upper-slow-crest-growth}. Thus the frequency $\Omega$ should be in the set
\begin{eqnarray}\nonumber && \hskip-10pt
    \frac{5^{2/3}\mu\mathrm{Fr}_\mathrm{m}^{10/3}}{2^{14/3}}\mathrm{Ga} \ll\Omega\ll 
    \frac{2^{8/3}}{5^{2/3}3^4\mu^2\mathrm{Fr}_\mathrm{m}^{16/3}},
    \\ && \hskip-22pt
    \Omega \ll \operatorname{min}\left\{ \frac{\mathrm{Ga}}{4\mu\mathrm{Fr}_\mathrm{m}^2}\left( \frac{2^{14/3}\mu\mathrm{Fr}_\mathrm{m}^{2/3}}{5^{2/3}\mathrm{Ga}}\right)^{1/b},\frac{\left({\mathrm{Ga}/2}\right)^{\frac{b-1}{b}}}{\mu\mathrm{Fr}^2_\mathrm{m}}\right\}.
\end{eqnarray}
Then we can obtain following constraint on properties of sand and liquid expressed via Galileo number $\mathrm{Ga}$:
\begin{eqnarray}\nonumber && \hskip0pt
    \mathrm{Ga}\ll\frac{2^{22/3}}{5^{4/3}\cdot3^4\mu^3\mathrm{Fr}_\mathrm{m}^{26/3}},\,\ \mathrm{Ga}\ll\frac{2^{(11b+3)/3}}{\left(\mu\mathrm{Fr}^{8/3}_\mathrm{m}5^{1/3}\right)^{2b}}, \\ \nonumber && \hskip0pt
    \mathrm{Ga}\ll\frac{2^{14/3}\mu\mathrm{Fr}_\mathrm{m}^{2/3}}{5^{2/3}}\left(\frac{2^{8/3}}{5^{2/3}\mu^2\mathrm{Fr}_\mathrm{m}^{16/3}}\right)^{b},\text{ so}\\ \label{numeric-Ga-constraint-upper-threshold} && \hskip0pt
    \mathrm{Ga}\ll\operatorname{min}\left\{6\cdot10^{-5}, 4\cdot0.02^{b}, 2\cdot0.04^b \right\}.
\end{eqnarray}
The constraint (\ref{numeric-Ga-constraint-upper-threshold}) remains independent on the value of the exponent $b$ for $b<3$ that is very common situation in practice. So the analysis is conducted only for case $b<3$ if the excess of the threshold $\mathrm{Fr}_c$ is sufficient.


\bigskip


\begin{thebibliography}{}
    \bibitem{charru2013sand}
    F. Charru, B. Andreotti, and P. Claudin, “Sand ripples and dunes,” Annual Review of Fluid Mechanics \textbf{45}, 469–493 (2013).
    \bibitem{best2005fluid}
    J. Best, “The fluid dynamics of river dunes: A review and some future research directions,” Journal of Geophysical Research: Earth Surface \textbf{110} (2005).
    \bibitem{de2021impact}
    I. de Santiago, P. Camus, M. Gonzalez, P. Liria, I. Epelde, G. Chust, A. Del Campo, and A. Uriarte, “Impact of climate change on beach erosion in the basque coast (NE Spain),” Coastal Engineering \textbf{167}, 103916 (2021).
    \bibitem{marin2024cross}
    F. Marin and M. Vah, “Cross-shore sediment transport in the coastal zone: a review,” Water \textbf{16}, 957 (2024).
    \bibitem{schaflinger1995experimental}
    U. Schaflinger, A. Acrivos, and H. Stibi, “An experimental study of viscous resuspension in a pressure-riven plane channel flow,” International journal of multiphase flow \textbf{21}, 693–704 (1995).
    \bibitem{stevenson2001transport}
    P. Stevenson, R. Thorpe, J. Kennedy, and C. McDermott, “The transport of particles at low loading in near-horizontal pipes by intermittent flow,” Chemical Engineering Science \textbf{56}, 2149–2159 (2001).
    \bibitem{bagnold1946motion}
    R. A. Bagnold, “Motion of waves in shallow water. Interaction between waves and sand bottoms,” Proceedings of the Royal Society of London. Series A. Mathematical and Physical Sciences \textbf{187}, 1–18 (1946).
    \bibitem{sleath1976rolling}
    J. F. Sleath, “On rolling-grain ripples,” Journal of Hydraulic Research \textbf{14}, 69–81 (1976).
    \bibitem{manohar1955mechanics}
    M. Manohar et al., “Mechanics of bottom sediment movement due to wave action,” United States, Beach Erosion Board (1955).
    \bibitem{lyne1971unsteady}
    W. Lyne, “Unsteady viscous flow over a wavy wall,” Journal of Fluid Mechanics \textbf{50}, 33–48 (1971).
    \bibitem{schlichting1932berechnung}
    H. Schlichting, “Berechnung ebener periodischer greuzschtstr\"{o}mungen,” Physikalische Zeitschrift \textbf{33}, 327–335 (1932).
    \bibitem{schlichting1961boundary}
    H. Schlichting and J. Kestin, Boundary layer theory, Vol. 121 (Springer, 1961).
    \bibitem{rayleigh1884circulation}
    L. Rayleigh, “On the circulation of air observed in kundt’s tubes, and on some allied acoustical problems,” Philosophical Transactions of the Royal Society of London \textbf{175}, 1–21 (1884).
    \bibitem{uda1975solution}
    T. Uda and M. Hino, “A solution of oscillatory viscous flow over a wavy wall,” in Proceedings of the Japan Society of Civil Engineers, \textbf{237}, pp. 27–36 (1975).
    \bibitem{sleath1974mass}
    J. Sleath, “Mass transport over a rough bed,” J. Marine Res. \textbf{32}, 13–24 (1974).
    \bibitem{hara1990oscillating}
    T. Hara and C. C. Mei, “Oscillating flows over periodic ripples,” Journal of Fluid Mechanics \textbf{211}, 183–209 (1990).
    \bibitem{hara1990centrifugal}
    T. Hara and C. C. Mei, “Centrifugal instability of an oscillatory flow over periodic ripples,” Journal of Fluid Mechanics \textbf{217}, 1–32 (1990).
    \bibitem{benjamin1959shearing}
    T. B. Benjamin, “Shearing flow over a wavy boundary,” Journal of Fluid Mechanics \textbf{6}, 161–205 (1959).
    \bibitem{bagnold1956flow}
    R. A. Bagnold, “The flow of cohesionless grains in fluids,” Philosophical Transactions of the Royal Society of London. Series A, Mathematical and Physical Sciences \textbf{249}, 235–297 (1956).
    \bibitem{shields1936application}
    A. Shields, “Application of similarity principles and turbulence research to bed-load movement,” (1936).
    \bibitem{bagnold1973nature}
    R. A. Bagnold, “The nature of saltation and of ‘bedload’ transport in water,” Proceedings of the Royal Society of London. A. Mathematical and Physical Sciences \textbf{332}, 473–504 (1973).
    \bibitem{ouriemi2009sediment}
    M. Ouriemi, P. Aussillous, and E. Guazzelli, “Sediment dynamics. Part 1. Bed-load transport by laminar shearing flows,” Journal of Fluid Mechanics \textbf{636}, 295–319 (2009).
    \bibitem{amoudry2008review}
    L. Amoudry, “A review on coastal sediment transport modelling,” Proudman Oceanographic Laboratory (2008).
    \bibitem{engelund1970instability}
    F. Engelund, “Instability of erodible beds,” Journal of Fluid Mechanics \textbf{42}, 225–244 (1970).
    \bibitem{blondeaux1990sand}
    P. Blondeaux, “Sand ripples under sea waves part 1. Ripple formation,” Journal of Fluid Mechanics \textbf{218}, 1–17 (1990).
    \bibitem{grass1982bed}
    A. J. Grass and R. N. Ayoub, “Bed load transport of fine sand by laminar and turbulent flow,” in Coastal Engineering 1982, pp. 1589–1599, (1982).
    \bibitem{sleath1978measurements}
    J. F. Sleath, “Measurements of bed load in oscillatory flow,” Journal of the waterway, port, coastal and ocean division \textbf{104}, 291–307 (1978).
    \bibitem{vittori1990sand}
    G. Vittori and P. Blondeaux, “Sand ripples under sea waves part 2. Finite-amplitude development,” Journal of Fluid Mechanics \textbf{218}, 19–39 (1990).
    \bibitem{vittori1992sand}
    G. Vittori and P. Blondeaux, “Sand ripples under sea waves part 3. Brick-pattern ripple formation,” Journal of Fluid Mechanics \textbf{239}, 23–45 (1992).
    \bibitem{roos2001sand}
    P. C. Roos and P. Blondeaux, “Sand ripples under sea waves. part 4. tile ripple formation,” Journal of fluid mechanics \textbf{447}, 227–246 (2001).
    \bibitem{fredsoe1974development}
    J. Fredsøe, “On the development of dunes in erodible channels,” Journal of Fluid Mechanics \textbf{64}, 1–16 (1974).
    \bibitem{samadani2001angle}
    A. Samadani and A. Kudrolli, “Angle of repose and segregation in cohesive granular matter,” Physical Review E 64, 051301 (2001).
    \bibitem{pahtz2020physics}
    T. P\"ahtz, A. H. Clark, M. Valyrakis, and O. Dur\'an, “The physics of sediment transport initiation, cessation, and entrainment across aeolian and fluvial environments,” Reviews of Geophysics \textbf{58}, e2019RG000679 (2020).
    \bibitem{charru2002instability}
    F. Charru and H. Mouilleron-Arnould, “Instability of a bed of particles sheared by a viscous flow,” Journal of Fluid Mechanics \textbf{452}, 303–323 (2002).
    \bibitem{charru2006ripple}
    F. Charru and E. Hinch, “Ripple formation on a particle bed sheared by a viscous liquid. Part 1. Steady flow,” Journal of Fluid Mechanics \textbf{550}, 111–121 (2006).
    \bibitem{claudin2011transport}
    P. Claudin, F. Charru, and B. Andreotti, “Transport relaxation time and length scales in turbulent suspensions,” Journal of Fluid Mechanics \textbf{671}, 491–506 (2011).
    \bibitem{pitaevskii1981physical}
    L. P. Pitaevskii and E. M. Lifshitz, Physical Kinetics: Volume 10 (Pergamon Press Ltd., 1981).
    \bibitem{vittori2024prediction}
    G. Vittori and P. Blondeaux, “On the prediction of the characteristics of sand ripples at the bottom of sea waves,” Earth-Science Reviews \textbf{252}, 104753 (2024).
    \bibitem{blondeaux2015theoretical}
    P. Blondeaux, E. Foti, and G. Vittori, “A theoretical model of asymmetric wave ripples,” Philosophical transactions. Series A, Mathematical, physical, and engineering sciences \textbf{373}, 20140112 (2015).
    \bibitem{honji1980flows}
    H. Honji, A. Kaneko, and N. Matsunaga, “Flows above oscillatory ripples,” Sedimentology \textbf{27}, 225–229 (1980).
    \bibitem{duck1978oscillatory}
    P. Duck, “Oscillatory flow through constricted or dilated channels and axisymmetric pipes,” Proceedings of the Royal Society of London. A. Mathematical and Physical Sciences \textbf{363}, 335–355 (1978)
\end{thebibliography}
\end{document}